\documentclass{article}
\usepackage{PRIMEarxiv}
\usepackage[T1]{fontenc}
\usepackage[numbers,square,sort]{natbib}
\usepackage{amsmath,amssymb,amsfonts}
\usepackage{graphicx,multirow,booktabs}
\usepackage{microtype}
\usepackage[hidelinks]{hyperref}
\usepackage{url}
\usepackage{placeins}
\title{SALF: A Similarity-Aware Association Learning Framework for Cold-Start Protein--Protein Interaction Prediction}
\author{Wenbo Zhang \\ College of Computer and Information Science, \\ Southwest University \\ Chongqing, China \\ \texttt{z13996091260@email.swu.edu.cn}
\And Qingxu Xian\thanks{Corresponding author.} \\ College of Computer and Information Science, \\ Southwest University \\ Chongqing 400715, China \\ \texttt{xyaelqox@email.swu.edu.cn}}
\date{}
\begin{document}
\makeatletter
\immediate\write\@auxout{\string\citation{IEEEtranBSTCTL}}
\makeatother
\maketitle
\begin{abstract}
Cold-start protein--protein interaction (PPI) prediction supports functional characterization of newly discovered proteins and the investigation of host--pathogen mechanisms. The central difficulty is to model similarities between unseen and known proteins, yet existing methods capture these cross-protein relationships only implicitly and therefore fail to fully exploit potentially transferable association information when PPI records are sparse or absent. To address this issue, we develop a Similarity-Aware Association Learning Framework (SALF) with two complementary designs: (1) a graph neural network encoder learns complementary protein representations by adaptively aggregating multimodal knowledge graphs; (2) a similarity-guided association retrieval module identifies related training proteins from their shared biomedical neighbors and conditionally incorporates the available interaction evidence into the neural prediction. These designs explicitly model similarities between unseen and known proteins and exploit latent association information beyond sparse or unavailable PPI neighborhoods. Experiments on two human PPI datasets show that SALF consistently achieves superior overall performance over six representative baselines across both cold-start tasks.
\end{abstract}
\section{Introduction}
Cold-start protein--protein interaction (PPI) prediction concerns proteins for which experimentally verified interaction partners are not yet available. Recovering these missing connections can place an unseen protein within cellular pathways, associate it with disease-related molecular processes, and narrow the set of pairs requiring laboratory assays. However, experimentally validated PPI data remain incomplete and biased toward extensively studied proteins, leaving many proteins with little or no interaction evidence~\cite{gillisBias}. Cold-start PPI prediction therefore seeks to infer their potential partners from information available beyond known interactions~\cite{lvInterNovel}.

Despite this need, most computational studies still focus on conventional PPI prediction, where candidate proteins usually have some observed interaction evidence. When these methods are applied to proteins without any recorded interactions, the limitations of their primary information sources become more pronounced. Structure-based methods describe candidate interfaces, but large-scale structure generation and geometric processing impose substantial computational overhead~\cite{TAGPPI}. Sequence-based methods can operate without interaction records, but the learned representation is dominated by information internal to the amino-acid chain and does not directly reveal which characterized proteins occupy comparable biomedical contexts~\cite{HNSPPI,EResCNN,HEENN}. Topology-driven graph neural networks capture relational dependencies when informative edges are present. However, as neighborhood support diminishes, their representations become less reliable and an isolated protein receives no PPI-derived context~\cite{KGF}. These methods lack an explicit mechanism for aligning a PPI-unobserved protein with characterized proteins, leaving latent cross-protein associations insufficiently explored.

Therefore, we introduce SALF, a Similarity-Aware Association Learning Framework for cold-start PPI prediction. Its first component is a graph neural network encoder that aggregates heterogeneous biomedical associations into protein representations without taking the PPI topology as graph input. Its second component retrieves training proteins with similar association neighborhoods and selectively incorporates available interaction evidence into the neural estimate. The encoder supplies relational descriptions for new proteins that lack PPI neighborhoods, while retrieval makes the similarity between new and characterized proteins directly usable for prediction. This design is motivated by multimodal and latent representation learning, which shows that heterogeneous external relations can complement sparse supervised observations~\cite{wu2024mkgfenn,wu2023graphincorporated,wu2024mmlf}. It is also related to robust incomplete-data modeling, where hidden structures are recovered from high-dimensional sparse observations~\cite{wu2025orautoencoder,zhuo2025tkdd}. By these two modules, the model can capture cross-protein association information that conventional methods representations leave insufficiently explored.

The main contributions of this work are summarized as follows:
\begin{itemize}
    \item We propose SALF for effective cold-start PPI prediction, and experiments on two human PPI datasets show that it achieves the best results on most evaluation metrics among all seven compared methods in both cold-start tasks.
    \item We construct a protein association encoder that learns protein representations by adaptively aggregating multimodal biomedical knowledge graph.
    \item We introduce similarity-guided retrieval for unseen proteins, using only available interaction evidence from association-matched training proteins and reverting to the neural estimate when retrieval provides none.
\end{itemize}

\section{Related Work}

\subsection{Structure-Based PPI Prediction}
Structure-based PPI prediction aims to infer interactions from three-dimensional protein conformations and candidate binding interfaces. With the progress of protein structure prediction, structural information has become increasingly useful for analyzing contact regions, geometric compatibility, and possible interaction mechanisms. For example, TAGPPI represents proteins with spatial structural information to improve PPI prediction~\cite{TAGPPI}. Such methods can provide physically meaningful evidence that is difficult to obtain from pair labels alone. Incomplete representation learning studies also show that robust feature construction is important when direct observations are insufficient~\cite{wu2025tnnls,you2023tkde}.

However, structure-based prediction is not a practical solution for cold-start PPI screening. Experimental structures are unavailable for many proteins, and structure prediction followed by interface modeling or geometric processing can introduce substantial computational overhead at large scale. More importantly, geometry-oriented representations mainly describe molecular shape and contact potential, but they do not directly model whether a new protein is associated with characterized proteins through shared biomedical contexts.

\subsection{Sequence-Based PPI Prediction}
Sequence-based methods predict PPIs from amino-acid information and can naturally process proteins that have no recorded interaction partners. EResCNN uses an ensemble residual convolutional neural network to learn interaction-related sequence representations~\cite{EResCNN}. HNSPPI combines sequence information with network-derived features to strengthen paired protein modeling~\cite{HNSPPI}. BaPPI introduces a balanced learning framework for PPI prediction~\cite{BaPPI}, and HEENN adopts a hybrid ensemble end-to-end neural architecture for accurate PPI prediction~\cite{HEENN}.

Earlier sequence models encode amino acid composition and local order~\cite{youDescriptors}. For example, You et al.~\cite{youLowRankPPI} form a matrix of adjacent amino acids for each protein and approximate it with a low-rank matrix before classifying pairs. Sparse classifiers have also used global sequence descriptors~\cite{huangGlobal} and pseudo-substitution matrices~\cite{huangSubstitution}. A different source of information is coevolution. Researchers have examined it in substrate recognition~\cite{huCleavage} and extracted coevolutionary patterns for large-scale PPI prediction~\cite{huCoevolution,huDistributed}.

However, these methods mainly encode intrinsic sequence information. Related high-dimensional representation methods suggest that sparse supervision often requires additional structure beyond isolated features~\cite{wu2026tpami,biAuto}. As a result, sequence-based PPI predictors may miss transferable relational clues when PPI labels around a new protein are sparse or absent.

\subsection{Graph-Based PPI Prediction}
Graph-based methods use network topology to represent proteins through their observed interaction neighborhoods. Classical network predictors rely on local similarity, diffusion, matrix factorization, or subgraph patterns, while graph neural networks further learn neighborhood aggregation functions from interaction graphs. Biomedical graph learning has also been widely used in related interaction-prediction problems, such as drug--drug interaction modeling and heterogeneous biological relation mining~\cite{wu2024mkgfenn,hinRNA,metaRNA}. In PPI prediction, graph-based models can capture relational dependencies that are difficult to express with isolated pair features, and KGF combines knowledge-graph information with PPI modeling in an end-to-end architecture~\cite{KGF}.

Collaborative filtering estimates missing links from known interaction profiles~\cite{luoCF,luoTopology}. A variational graph autoencoder can combine those profiles with sequence information and higher-order connectivity~\cite{luoVGAE}. The distinction matters for an unseen protein. Its sequence is available even when its row in the training interaction matrix contains no observations.

Graph convolution can exploit correlations between nodes~\cite{nodeCollab}, extend aggregation to more distant neighbors~\cite{kHop}, or use personalized PageRank to propagate information through two channels~\cite{linDual}. Other models adapt the contribution of adjacent nodes~\cite{neighborRes} or distinguish messages from similar and dissimilar neighbors~\cite{polarMP}. Each approach depends on which edges are available at prediction time. SALF uses edges to auxiliary entities for this step.

A related task is to recover protein complexes from a network. Methods for this task include cluster optimization~\cite{huComplex} and link clustering for overlapping complexes~\cite{huOverlap}. Fuzzy clustering allows partial group membership in complex networks~\cite{huFuzzy}, and multiview fusion extends this idea to protein complex identification~\cite{multiComplex}. A shared group can suggest where to look for interactions, but membership alone cannot establish that two particular proteins interact.

Topology-driven methods are sensitive to the availability and reliability of observed neighborhoods. For cold-start proteins, the key difficulty is sharper: a new protein may have few or no PPI edges, making topology-based message passing unreliable or impossible. Latent factorization studies further suggest that unobserved associations should be recovered through transferable low-dimensional structure rather than treated as missing noise~\cite{wu2023book,predictionSampling}. Robust incomplete-data representation learning provides similar evidence that reliable representations can be extracted under sparse or corrupted observations~\cite{wu2025orautoencoder,wu2026tdsc}. Therefore, directly relying on the PPI graph can weaken representation learning exactly in the scenario where prediction is most needed.

\subsection{Learning from Sparse Interaction Matrices}
Let $A$ denote a partially observed interaction matrix. A factor model estimates an unobserved $A_{ij}$ from representations of its two endpoints. For an undirected network, the estimate should be invariant to exchanging $i$ and $j$. Symmetric factorization uses a common set of factors for both endpoints~\cite{symLatent,secondSym}. Relaxed and generalized formulations change the constraints on those factors~\cite{zhongRelaxed,zhongGeneralized}, while other models impose several constraints jointly~\cite{zhongMulti}. Dual-stream graph networks can also preserve symmetry~\cite{symmetricGNN}. SALF addresses the same property by training on both orientations of a pair. This augmentation alone does not guarantee identical scores in the two orientations.

When some entries in a row are known, their influence depends on preprocessing and training bias~\cite{yuanBias}, regularization~\cite{chengElastic}, and the divergence used to fit the observations~\cite{yuanDivergence}. Randomized factors offer another way to represent a large sparse matrix~\cite{shangRandom}. Neural approaches reconstruct entries with nonnegative autoencoders~\cite{biAuto} or account for recommendation bias when learning from observed examples~\cite{huang2024tce}. Two-stream models couple graph convolution with latent features~\cite{biTwoStream,biLight}.

The cost of fitting these models has motivated convergence analyses of multiplicative updates~\cite{liuConvergence}, generalized update rules~\cite{yuanGeneralized}, and proximal alternating-direction methods~\cite{biProximal}. Solvers for symmetric models include alternating-direction updates~\cite{zhongADMM} and truncated Newton steps~\cite{liNewton}. Feedback controllers can adjust the updates during training~\cite{yuanPI,liPID}, while evolutionary search and particle swarm optimization can tune hyperparameters~\cite{chenHyper,chenHierarchical}. Parallel first-order methods~\cite{qinParallel} and distributed second-order methods~\cite{wangDistributed} address computational scale. Even an exact fit to the observed entries leaves a basic ambiguity for a new protein. If its entire row is unobserved, a loss evaluated only on observed pairs contains no term involving its individual factor. Auxiliary associations give SALF a way to represent that endpoint.

\subsection{Constructing and Comparing Neighborhoods}
Biomedical association models use different relations to define a neighborhood. Examples include local structure for lncRNA--miRNA prediction~\cite{hinRNA}, metapaths for miRNA--drug prediction~\cite{metaRNA}, and regulatory relations for drug repositioning~\cite{regDrug}. Work on compound--target prediction has also studied domain adaptation~\cite{qiaoAdapt} and hypergraphs connecting multiple biomedical entities~\cite{qiaoTargets}. In SALF, two proteins can share a disease even when their sets of associated drugs are disjoint. Computing a separate overlap for each relation keeps this distinction visible.

The choice of edges also arises when constructing graphs from observations outside biology. Mao and Xiao used complex networks to forecast time series~\cite{maoComplex}. Subsequent work used visibility graphs for construction cost prediction~\cite{maoVisibilityIndex}, attention over weighted visibility edges for forecasting~\cite{maoVisibilityAttention}, and a similarity index to compare patterns in carbon prices~\cite{maoSimVG}. In SALF, the auxiliary graph comes from recorded biological associations. Similarity determines which training proteins supply labels after the graph has been constructed.

When should a prediction borrow evidence from other individuals? Location prediction studies have considered sparse trajectories~\cite{liSparseTrajectory} and combined a person's history with group trajectories~\cite{liGroupTrajectory}. Two other approaches to combining information are to learn dependencies in different geometric spaces for motion prediction~\cite{jiBehavior} and to model interactions between modalities for image fusion~\cite{liCrossModality}. SALF separates these decisions. The encoder combines the associations of one protein, whereas retrieval draws on other proteins only when a relevant training label is available.

The retrieval rule also depends on what the query specifies. For example, a text-to-SQL system can use a database schema to constrain its search~\cite{wu2026schemarag}. For a protein query, matching the auxiliary neighborhood is only the first step. A reference protein can contribute to the score only if the training data contain a label for the required pair.

\subsection{Missing Observations and Uncertain Evidence}
The amount of data stored and the availability of evidence for a particular entity are distinct. In energy applications, measurements may be stored using adaptive encoding~\cite{deng2023tsc} or used to forecast future trade flows~\cite{yu2026tii}. A held-out protein has no interaction history in the training set, even if all measured interactions among training proteins have been retained.

An absent label, an unreliable label, and an absent feature have different consequences for prediction. Work on data streams studies incomplete features and labels~\cite{you2024tkde}, mixed feature types with partial supervision~\cite{wu2023aaai}, and delayed feedback~\cite{wang2026kdd}. Feature selection can exploit sparse observations~\cite{xu2025tfuzz,xu2025tsmc} or local causal structure~\cite{you2023infosci}. Rough-set methods address attribute reduction~\cite{yang2024ins1} and uncertain neighborhood assignments~\cite{yang2024tfuzz}. Three-way decisions have also been studied for nearest-neighbor classification~\cite{yang2024ins2} and outlier detection~\cite{yang2025tfuzzoutlier}. In the cold-start split used here, the missing information is specifically the set of training interactions incident to a held-out protein.

The distinction affects how retrieved evidence should be interpreted. Studies of dependent evidence examine how multiple sources can convey overlapping information~\cite{maoDependent}. Work on noisy labels shows that even a known noise transition matrix can leave training unstable~\cite{fengNoise}. A high similarity score in SALF measures overlap between biomedical neighborhoods. It does not establish that the retrieved labels are independent or free of experimental error.

\section{The Proposed Method}
\subsection{Problem Formulation}
Given a protein set $\mathcal{P}$, the PPI pairs are represented as:
\begin{equation}
  \mathcal{D}=\{(p_i,p_j,y_{ij})\mid y_{ij}\in\{0,1\}\}
  \label{eq:pairs}
\end{equation}
where $y_{ij}$ indicates whether proteins $p_i$ and $p_j$ interact. In the cold-start setting, proteins are divided into disjoint known proteins $\mathcal{P}_{known}$ and unknown proteins $\mathcal{P}_{unknown}$.

During the training phase, the model is only supervised by the interaction information from known proteins $\mathcal{P}_{known}\times\mathcal{P}_{known}$. And during the testing phase, we set up two types of tasks, namely Task1 $\mathcal{P}_{unknown}\times\mathcal{P}_{known}$ and Task2 $\mathcal{P}_{unknown}\times\mathcal{P}_{unknown}$, to comprehensively evaluate the model's ability in handling cold-start PPI scenarios.

\subsection{Multimodal Knowledge Graph Encoder}
To provide relational evidence beyond the observed PPI network, four types of biomedical associations are used, including protein--drug, protein--disease, protein--miRNA, and protein--lncRNA associations. These associations describe proteins from complementary biomedical perspectives and form a multimodal knowledge graph. Similar cross-source designs have been shown effective for biomedical interaction learning~\cite{wu2026cmfeln,qiaoTargets}. Related high-dimensional representation studies also indicate that multiple complementary views can improve learning under incomplete observations~\cite{liang2023mma,wu2026tsmc}. They are represented as:
\begin{equation}
  G=(\mathcal{P},\mathcal{E},\mathcal{R})
  \label{eq:graph}
\end{equation}
where $\mathcal{P}$ denotes protein nodes, $\mathcal{E}$ denotes biomedical entity nodes, and $\mathcal{R}$ denotes typed association edges between proteins and biomedical entities. Specifically, $(p,e,r)\in\mathcal{R}$ indicates that protein $p$ is connected with entity $e$ through relation type $r$.

The learning process of the encoder starts by initializing embeddings for protein nodes, biomedical entity nodes and relation types. Specifically, each protein node $p$, entity node $e$ and relation $r$ is encoded as: $x_p^{(0)},x_e^{(0)},x_r^{(0)}\in\mathbb{R}^d$, where $d$ denotes the embedding dimension. For protein $p$, its relation-aware neighborhood is denoted as:
\begin{equation}
  \mathcal{N}(p)=\{i\mid(p,e_i,r_i)\in\mathcal{R}\}
  \label{eq:neighbors}
\end{equation}
At the $l$-th GNN layer, the message passed by the $i$-th association edge is computed as:
\begin{equation}
  m_i^{(l)}=\sigma\left(W_m^{(l)}\left(x_{e_i}^{(l-1)}\odot x_{r_i}^{(l-1)}\right)+b_m^{(l)}\right)
  \label{eq:message}
\end{equation}
where $\odot$ denotes the Hadamard product. This operation modulates the entity representation by its association type, so that messages from different biomedical relations are mapped into relation-specific semantic spaces. The neighborhood representation of protein $p$ is then obtained by aggregating all messages:
\begin{equation}
  h_{\mathcal{N}(p)}^{(l)}=\frac{1}{|\mathcal{N}(p)|}\sum_{i\in\mathcal{N}(p)}m_i^{(l)}
  \label{eq:aggregate}
\end{equation}
Finally, the protein representation is updated by combining its previous-layer representation and the aggregated neighborhood representation:
\begin{equation}
  x_p^{(l)}=\sigma\left(W_o^{(l)}[x_p^{(l-1)}\Vert h_{\mathcal{N}(p)}^{(l)}]+b_o^{(l)}\right)
  \label{eq:update}
\end{equation}
After $L$ layers, the final protein embedding is denoted as $x_p=x_p^{(L)}$. Through this process, heterogeneous biomedical associations are transformed into a unified protein representation.

\subsection{Fusion and Prediction}
After the multimodal knowledge graph encoder, each protein is represented by its final embedding. For a protein pair $(p_i,p_j)$, the two embeddings are first fused by concatenation to form the pair-level representation:
\begin{equation}
  z_{ij}=[x_{p_i}\Vert x_{p_j}]
  \label{eq:pair-embedding}
\end{equation}
Here, $\Vert$ denotes the concatenation operation. The fused representation is then fed into a multi-layer perceptron to model the nonlinear dependency between the two proteins:
\begin{equation}
  u_{ij}^{(l)}=\sigma\left(W^{(q)}u_{ij}^{(l-1)}+b^{(l)}\right),\quad u_{ij}^{(0)}=z_{ij}
  \label{eq:mlp}
\end{equation}
where $l$ denotes the layer index of the MLP, and $W^{(l)}$ and $b^{(l)}$ are trainable parameters. The neural interaction score is finally obtained by a sigmoid output layer:
\begin{equation}
  s_N(i,j)=\hat{y}_{ij}=\sigma\left(w^T u_{ij}^{(L)}+b\right)
  \label{eq:neural}
\end{equation}
where $L$ is the number of hidden layers and $\hat{y}_{ij}$ denotes the predicted probability that proteins $p_i$ and $p_j$ interact. During training, every old--old pair is augmented by its reversed orientation, following the undirected nature of PPI while retaining the ordered concatenation predictor. The model parameters are optimized by binary cross-entropy:
\begin{equation}
  \mathcal{L}=-\frac{1}{|D_t|}\sum_{(i,j,y_{ij})\in D_t}
  [y_{ij}\log\hat{y}_{ij}+(1-y_{ij})\log(1-\hat{y}_{ij})]
  \label{eq:loss}
\end{equation}

\subsection{Similarity-Guided Association Retrieval}
To address the cold-start problem, we introduced a method based on similarity retrieval to explore the correlations between proteins. Retrieval-augmented learning has been widely used to exploit hidden structure in sparse observations~\cite{ratingNeighbors,tagNeighbors}. Privacy-preserving and robust latent factor learning further show that transferable association patterns can be extracted from incomplete networks and data matrices~\cite{he2026eswa,yu2026www}. For protein $p$, let $N_r(p)$ denote the biomedical entity neighbors connected to $p$ under relation $r$. Given two proteins $p$ and $q$, their overall association similarity is computed by averaging the Jaccard similarities over relation types:
\begin{equation}
  J(p,q)=\frac{1}{|T_{pq}|}\sum_{r\in T_{pq}}
  \frac{|N_r(p)\cap N_r(q)|}{|N_r(p)\cup N_r(q)|}
  \label{eq:jaccard}
\end{equation}
where $T_{pq}$ is the set of relation types with a non-empty union for proteins $p$ and $q$. This relation averaging prevents dense association types from dominating sparse but informative relations.

For each new protein $u$, the $k$ old proteins with the highest association similarity are selected as its reference set $K(u)$. The contribution of each reference protein $a\in K(u)$ is normalized as:
\begin{equation}
  w_{ua}=\frac{J(u,a)}{\sum_{b\in K(u)}J(u,b)}
  \label{eq:weight}
\end{equation}
Let $\ell(a,b)$ denote the observed old--old label of the undirected pair $(a,b)$. For a query $(u,j)$, the new protein $u$ is represented by its reference proteins in $K(u)$. The retrieval score is computed as a weighted average of these available labels:
\begin{equation}
  s_J(u,j)=\frac{\sum_{a\in K_L(u,j)}w_{ua}\ell(a,j)}
                 {\sum_{a\in K_L(u,j)}w_{ua}}
  \label{eq:task1}
\end{equation}
For a query $(u,v)$, both new proteins are first mapped to their reference sets. The retrieval score is computed as:
\begin{equation}
  s_J(u,v)=\frac{\sum_{(a,b)\in K_L(u,v)}w_{ua}w_{vb}\ell(a,b)}
                 {\sum_{(a,b)\in K_L(u,v)}w_{ua}w_{vb}}
  \label{eq:task2}
\end{equation}
Subsequently, the retrieval score is further combined with the neural prediction score to form the final interaction score. When $s_J$ is available, the final score is computed as:
\begin{equation}
  s_F=(1-\lambda)s_N+\lambda s_J
  \label{eq:final}
\end{equation}

\section{Experiments and Results}
\subsection{General Settings}

\textbf{Datasets.} We use two human PPI benchmark datasets to evaluate the proposed SALF model. Both datasets contain four types of auxiliary biomedical associations, including protein--drug, protein--disease, protein--miRNA, and protein--lncRNA relations. These auxiliary entities provide external biological contexts analogous to the heterogeneous knowledge sources used in representation and interaction learning~\cite{hinRNA,metaRNA,regDrug}. The statistics of the processed datasets are summarized in Table~\ref{tab:data}.

\begin{table}[htbp]
\caption{Statistics of the Studied Datasets}
\label{tab:data}
\centering
\resizebox{0.65\textwidth}{!}{%
\begin{tabular}{cccccc}
\hline
Dataset & Subpart & Protein & Relation & Entity & Triplet \\
\hline
\multirow{6}{*}{\textit{Dataset1}}
& Protein-Drug & 613 & 1 & 969 & 11,107 \\
& Protein-LncRNA & 164 & 1 & 12 & 690 \\
& Protein-miRNA & 489 & 1 & 271 & 4,944 \\
& Protein-Disease & 832 & 1 & 692 & 25,087 \\
& All & 1,649 & 4 & 1,944 & 41,828 \\
& PPI Network & 1,649 & 1 & -- & 19,237 \\
\hline
\multirow{6}{*}{\textit{Dataset2}}
& Protein-Drug & 2,226 & 1 & 7,079 & 19,057 \\
& Protein-LncRNA & 1,304 & 1 & 1,108 & 4,826 \\
& Protein-miRNA & 1,965 & 1 & 945 & 7,303 \\
& Protein-Disease & 3,899 & 1 & 4,457 & 25,573 \\
& All & 4,283 & 4 & 13,589 & 56,759 \\
& PPI Network & 4,283 & 1 & -- & 26,017 \\
\hline
\end{tabular}}
\end{table}

\textbf{Evaluation Metrics.} The model is evaluated using accuracy (ACC), sensitivity (SEN), precision (PRE), F1, AUC, and area under the precision--recall curve (AUPR). These metrics measure prediction performance from different perspectives, including classification correctness, positive-sample detection, ranking ability, and robustness under class imbalance. All reported results are calculated over five protein-level folds to avoid random pair-split overestimation.

\textbf{Baselines.} SALF is compared with six representative PPI prediction models: TAGPPI~\cite{TAGPPI}, HNSPPI~\cite{HNSPPI}, EResCNN~\cite{EResCNN}, BaPPI~\cite{BaPPI}, KGF~\cite{KGF}, and HEENN~\cite{HEENN}. These baselines cover different modeling strategies, including spatial structure modeling, sequence representation learning, balanced learning, knowledge-graph fusion, and ensemble neural prediction. This comparison evaluates whether SALF can better handle proteins with sparse or unavailable PPI supervision. The cold-start protocol follows protein-level rather than pair-level partitioning.

\subsection{Comparison With Baselines.}

Tables~\ref{tab:task1} and~\ref{tab:task2} compare SALF with six baselines under two cold-start tasks. In Task 1, SALF obtains the best ACC, F1, AUC, and AUPR on Dataset1, improving the strongest competing results by 4.50, 2.19, 3.56, and 4.50 percentage points, respectively. On Dataset2, it achieves the best ACC and AUC, with gains of 7.67 and 4.00 percentage points. In the more difficult Task 2, SALF ranks first on five of six metrics on Dataset1 and still obtains the best ACC and AUC on Dataset2. Its average Friedman ranks are 2.00 and 2.08 for Tasks 1 and 2, respectively, showing stable overall performance across datasets and metrics.

\begin{table}[htbp]
\caption{Performance Comparison of SALF and Baseline Models on Task 1}
\label{tab:task1}
\centering
\renewcommand{\textbf}[1]{{\bfseries\boldmath #1}}
\footnotesize
\renewcommand{\arraystretch}{1.24}
\setlength{\tabcolsep}{3.0pt}
\resizebox{\textwidth}{!}{%
\begin{tabular}{lcccccccc}
\hline
Dataset & Metric & TAGPPI & HNSPPI & EResCNN & BaPPI & KGF & HEENN & SALF \\
\hline
\multirow{6}{*}{\textit{Dataset1}}
& Acc  & $59.39\pm1.18$ & $63.33\pm0.41$ & $65.38\pm1.76$ & $66.40\pm1.41$ & $56.71\pm4.38$ & $62.81\pm1.46$ & \textbf{$70.90\pm2.20$} \\
& Rec  & $38.17\pm3.76$ & $63.72\pm0.91$ & $44.13\pm5.74$ & \textbf{$73.06\pm1.62$} & $22.54\pm2.90$ & $51.83\pm25.53$ & $70.22\pm5.91$ \\
& Pre  & $66.80\pm3.01$ & $63.56\pm0.78$ & $77.14\pm2.17$ & $64.78\pm2.69$ & \textbf{$79.52\pm0.49$} & $70.50\pm7.64$ & $72.00\pm4.48$ \\
& F1   & $48.42\pm2.59$ & $63.39\pm0.40$ & $55.92\pm4.32$ & $68.62\pm1.06$ & $35.08\pm3.57$ & $56.18\pm8.95$ & \textbf{$70.81\pm1.46$} \\
& Auc  & $62.60\pm2.03$ & $68.23\pm0.79$ & $75.39\pm1.24$ & $71.96\pm0.71$ & $75.16\pm2.81$ & $73.98\pm1.71$ & \textbf{$78.95\pm1.83$} \\
& Aupr & $65.11\pm1.35$ & $68.23\pm0.63$ & $74.77\pm1.14$ & $69.08\pm1.69$ & $72.39\pm2.06$ & $71.12\pm1.20$ & \textbf{$79.27\pm1.20$} \\
\hline
\multirow{6}{*}{\textit{Dataset2}}
& Acc  & $68.52\pm1.37$ & $57.20\pm0.50$ & $55.38\pm0.47$ & $62.95\pm3.18$ & $62.80\pm0.79$ & $66.33\pm3.67$ & \textbf{$76.19\pm0.58$} \\
& Rec  & $57.90\pm5.71$ & $57.18\pm0.77$ & \textbf{$84.91\pm0.64$} & $62.95\pm2.88$ & $42.88\pm3.42$ & $48.72\pm12.75$ & $61.22\pm6.71$ \\
& Pre  & $73.83\pm1.96$ & $57.23\pm0.51$ & $53.41\pm0.52$ & $46.10\pm3.11$ & $71.39\pm1.19$ & \textbf{$76.36\pm6.03$} & $65.56\pm2.62$ \\
& F1   & $64.66\pm2.95$ & $57.20\pm0.50$ & \textbf{$65.57\pm0.33$} & $53.18\pm2.58$ & $53.49\pm2.51$ & $58.34\pm7.99$ & $63.03\pm2.66$ \\
& Auc  & $77.12\pm1.11$ & $61.39\pm0.01$ & $55.34\pm0.50$ & $68.67\pm2.00$ & $69.88\pm0.87$ & $75.24\pm3.50$ & \textbf{$81.12\pm0.85$} \\
& Aupr & \textbf{$75.42\pm1.07$} & $63.42\pm0.51$ & $53.19\pm0.56$ & $51.78\pm0.90$ & $69.01\pm0.86$ & $75.41\pm3.68$ & $70.30\pm1.61$ \\
\hline
\multirow{3}{*}{* Statistic} & Win/Loss & 1/11 & 0/12 & 2/10 & 1/11 & 1/11 & 1/11 & 66/6 \\
& $p$-value & 0.01953 & 0.00391 & 0.00195 & 0.00195 & 0.01562 & 0.01367 & -- \\
& F-rank & 4.17 & 5.08 & 3.92 & 4.42 & 4.75 & 3.67 & \textbf{2.00} \\
\hline
\end{tabular}}
\vspace{1pt}
\parbox{\textwidth}{\textbf{Win/Loss:} comparison of SALF against each baseline. \textbf{p-value:} Wilcoxon signed-rank test results. \textbf{F-rank:} average Friedman rank across metrics.}
\end{table}

\begin{table}[htbp]
\caption{Performance Comparison of SALF and Baseline Models on Task 2}
\label{tab:task2}
\centering
\renewcommand{\textbf}[1]{{\bfseries\boldmath #1}}
\footnotesize
\renewcommand{\arraystretch}{1.24}
\setlength{\tabcolsep}{3.0pt}
\resizebox{\textwidth}{!}{%
\begin{tabular}{lcccccccc}
\hline
Dataset & Metric & TAGPPI & HNSPPI & EResCNN & BaPPI & KGF & HEENN & SALF \\
\hline
\multirow{6}{*}{\textit{Dataset1}}
& Acc  & $54.73\pm2.56$ & $50.22\pm1.31$ & $52.75\pm1.89$ & $57.48\pm2.28$ & $53.33\pm5.23$ & $53.41\pm3.35$ & \textbf{$63.91\pm3.08$} \\
& Rec  & $46.04\pm18.44$ & $50.25\pm1.81$ & $8.18\pm1.61$ & $59.91\pm6.33$ & $16.48\pm15.22$ & $18.36\pm6.86$ & \textbf{$64.25\pm5.81$} \\
& Pre  & $56.94\pm7.35$ & $49.73\pm2.63$ & \textbf{$79.16\pm5.12$} & $57.24\pm5.00$ & $53.97\pm5.44$ & $60.46\pm5.24$ & $64.07\pm6.27$ \\
& F1   & $49.47\pm7.58$ & $49.92\pm1.05$ & $14.78\pm2.69$ & $58.22\pm3.12$ & $22.86\pm17.60$ & $27.46\pm7.96$ & \textbf{$63.83\pm3.39$} \\
& Auc  & $57.60\pm3.31$ & $50.53\pm1.91$ & $63.56\pm2.54$ & $59.23\pm2.73$ & $52.59\pm5.20$ & $56.07\pm2.85$ & \textbf{$70.10\pm3.48$} \\
& Aupr & $57.43\pm5.17$ & $50.07\pm3.75$ & $63.82\pm2.87$ & $52.24\pm10.26$ & $49.28\pm1.10$ & $54.51\pm1.45$ & \textbf{$69.62\pm4.40$} \\
\hline
\multirow{6}{*}{\textit{Dataset2}}
& Acc  & $59.05\pm3.03$ & $51.47\pm0.54$ & $54.84\pm0.90$ & $58.29\pm2.15$ & $53.39\pm1.03$ & $55.79\pm0.71$ & \textbf{$69.93\pm1.48$} \\
& Rec  & $53.77\pm8.78$ & $51.48\pm0.69$ & \textbf{$84.99\pm2.34$} & $51.67\pm2.46$ & $49.47\pm12.44$ & $15.11\pm4.90$ & $47.41\pm8.52$ \\
& Pre  & $60.54\pm2.91$ & $51.28\pm1.78$ & $53.41\pm0.59$ & $40.11\pm0.86$ & $52.86\pm2.44$ & \textbf{$86.21\pm4.94$} & $56.68\pm6.18$ \\
& F1   & $56.62\pm5.46$ & $51.37\pm0.95$ & \textbf{$64.87\pm0.83$} & $45.15\pm1.44$ & $50.74\pm1.85$ & $25.40\pm6.84$ & $50.78\pm3.13$ \\
& Auc  & $62.74\pm4.74$ & $52.66\pm0.67$ & $54.69\pm0.83$ & $58.14\pm1.72$ & $53.28\pm1.95$ & $69.29\pm1.34$ & \textbf{$72.67\pm0.88$} \\
& Aupr & $61.31\pm4.07$ & $52.41\pm1.14$ & $52.89\pm1.31$ & $36.74\pm4.08$ & $52.19\pm3.42$ & \textbf{$70.66\pm1.24$} & $57.17\pm2.20$ \\
\hline
\multirow{3}{*}{* Statistic} & Win/Loss & 0/12 & 0/12 & 3/9 & 0/12 & 0/12 & 2/10 & 67/5 \\
& $p$-value & 0.02344 & 0.00195 & 0.00391 & 0.00781 & 0.06250 & 0.00781 & -- \\
& F-rank & 3.00 & 5.42 & 3.75 & 4.00 & 5.75 & 4.00 & \textbf{2.08} \\
\hline
\end{tabular}}
\end{table}

\FloatBarrier
\subsection{Ablation Study}
\begin{figure}[htbp]
\centering
\includegraphics[width=0.76\linewidth]{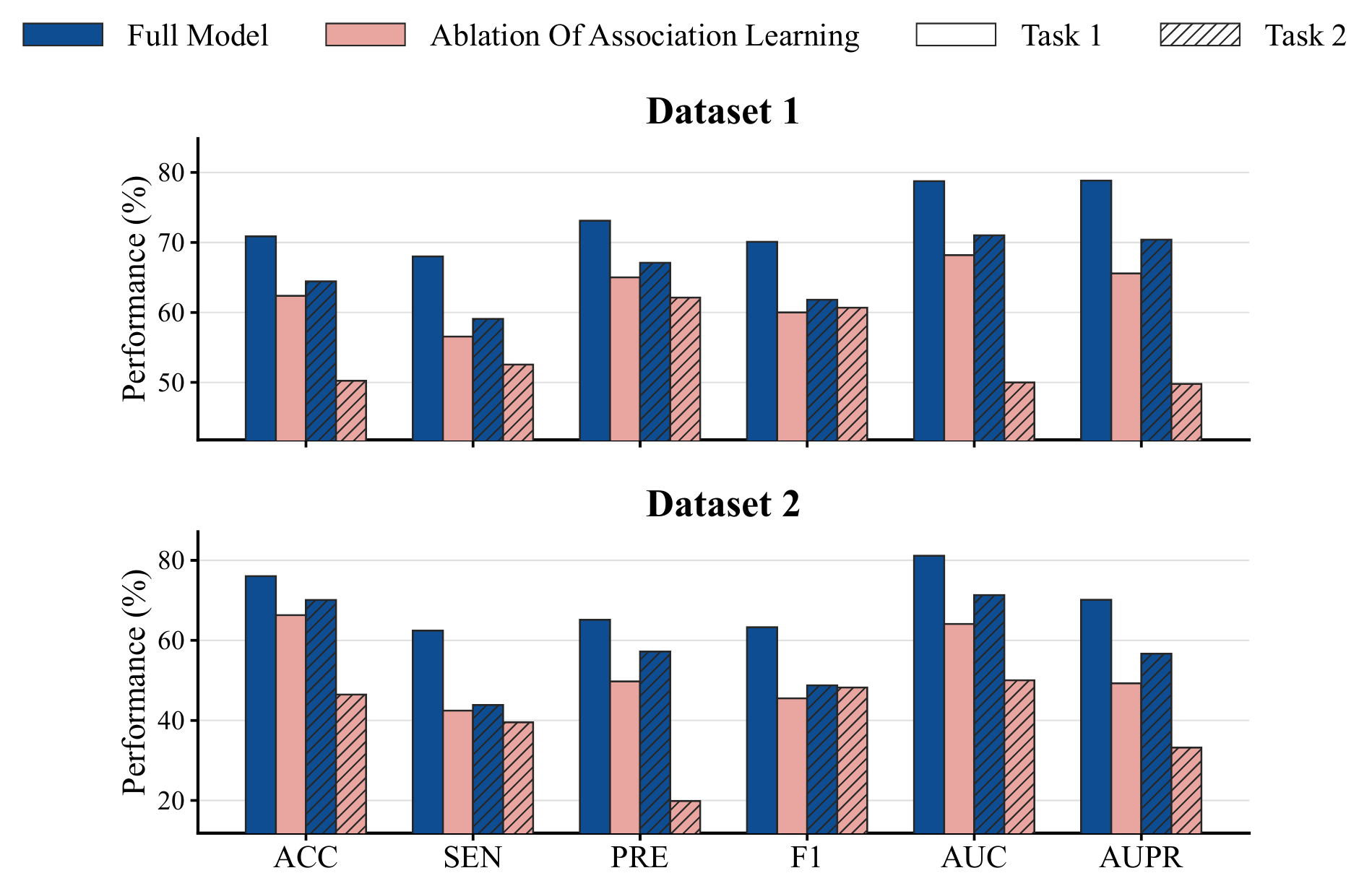}
\caption{Ablation comparison between the full model and the variant without association learning.}
\label{fig:ablation}
\end{figure}

Fig.~\ref{fig:ablation} compares the Full Model with Ablation Of Association Learning, which removes the similarity-guided association component. The full model consistently performs better, especially on AUC and AUPR. Its AUPR gains are 13.26, 20.62, 20.85, and 23.48 percentage points on Dataset1 Task 1, Dataset1 Task 2, Dataset2 Task 1, and Dataset2 Task 2, respectively. These results indicate that association learning supplies useful transferable evidence for cold-start prediction, particularly when both proteins in a query pair are new.

\FloatBarrier
\section{Conclusion}

This paper presented SALF for cold-start PPI prediction. The model separates auxiliary biological associations from PPI supervision, generates protein representations, and supplements neural prediction with association learning. Evaluation on two human PPI datasets showed consistent discrimination in both settings. Ablation study demonstrates that association learning improves metrics on both datasets despite sparse transfer coverage. SALF therefore provides a practical foundation for predicting interactions involving newly introduced proteins while maintaining a clear boundary between available auxiliary evidence and unseen PPI labels.

\setlength{\bibsep}{3pt plus 0.5pt minus 0.5pt}
\renewcommand{\bibfont}{\fontsize{9}{10.5}\selectfont}
\bibliographystyle{IEEEtran}
\bibliography{references}

@IEEEtranBSTCTL{IEEEtranBSTCTL,
  CTLuse_forced_etal       = {no},
  CTLdash_repeated_names   = {no}

}

@inproceedings{wu2024mkgfenn,
  author    = {Wu, Di and Sun, Wu and He, Yi and Chen, Zhong and Luo, Xin},
  title     = {{MKG-FENN}: A multimodal knowledge graph fused end-to-end neural network for accurate drug--drug interaction prediction},
  booktitle = {Proceedings of the AAAI Conference on Artificial Intelligence},
  volume    = {38},
  number    = {9},
  pages     = {10216--10224},
  year      = {2024},
  doi = {10.1609/aaai.v38i9.28887}
}

@article{xu2025tfuzz,
  author  = {Xu, Ruiyang and Wu, Di and Luo, Xin},
  title   = {Recursion-and-fuzziness reinforced online sparse streaming feature selection},
  journal = {IEEE Transactions on Fuzzy Systems},
  volume  = {33},
  number  = {8},
  pages   = {2574--2586},
  year    = {2025},
  doi = {10.1109/tfuzz.2025.3569272}
}

@article{wu2023graphincorporated,
  author  = {Wu, Di and He, Yi and Luo, Xin},
  title   = {A graph-incorporated latent factor analysis model for high-dimensional and sparse data},
  journal = {IEEE Transactions on Emerging Topics in Computing},
  volume  = {11},
  number  = {4},
  pages   = {907--917},
  year    = {2023},
  doi = {10.1109/tetc.2023.3292866}
}

@article{you2024tkde,
  author = {You, Dianlong and Yan, Huigui and Xiao, Jiawei and Chen, Zhen and Wu, Di and Shen, Limin and Wu, Xindong},
  title = {{Online Learning for Data Streams with Incomplete Features and Labels}},
  journal = {IEEE Transactions on Knowledge and Data Engineering},
  volume = {36},
  number = {9},
  pages = {4820--4834},
  year = {2024},
  doi = {10.1109/TKDE.2024.3374357},
  source = {https://wudi1989.github.io/Homepage/\#Publications},
  sourceposition = {Selected Publications, 2024, item 2},
  sourceurl = {https://ieeexplore.ieee.org/abstract/document/10476707}
}

@article{TAGPPI,
  author  = {Song, Bosheng and Luo, Xiaoyan and Luo, Xiaoli and Liu, Yuansheng and Niu, Zhangming and Zeng, Xiangxiang},
  title   = {Learning spatial structures of proteins improves protein--protein interaction prediction},
  journal = {Briefings in Bioinformatics},
  volume  = {23},
  number  = {2},
  pages   = {bbab558},
  year    = {2022},
  doi = {10.1093/bib/bbab558}
}

@article{HNSPPI,
  author  = {Xie, Shijie and Xie, Xiaojun and Zhao, Xin and Liu, Fei and Wang, Yiming and Ping, Jihui and Ji, Zhiwei},
  title = {{HNSPPI: a hybrid computational model combing network and sequence information for predicting protein--protein interaction}},
  journal = {Briefings in Bioinformatics},
  volume = {24},
  number = {5},
  pages   = {bbad261},
  year = {2023},
  doi = {10.1093/bib/bbad261}
}

@article{EResCNN,
  author  = {Gao, Hongli and Chen, Cheng and Li, Shuangyi and Wang, Congjing and Zhou, Weifeng and Yu, Bin},
  title   = {Prediction of protein--protein interactions based on ensemble residual convolutional neural network},
  journal = {Computers in Biology and Medicine},
  volume  = {152},
  pages   = {106471},
  year    = {2023},
  doi = {10.1016/j.compbiomed.2022.106471}
}

@article{HEENN,
  author = {Yang, Jie and Lan, Xijie and Wang, Guoyin and Chen, Zhong and Chen, Yuwen and Wu, Di},
  title = {{A Hybrid Ensemble End-to-End Neural Network for Accurate Protein-Protein Interactions Prediction}},
  journal = {IEEE Transactions on Computational Biology and Bioinformatics},
  volume = {22},
  number = {6},
  pages = {2540--2553},
  year = {2025},
  doi = {10.1109/tcbbio.2025.3593469},
  source = {https://wudi1989.github.io/Homepage/\#Publications},
  sourceposition = {Selected Publications, 2025, item 6},
  sourceurl = {https://ieeexplore.ieee.org/abstract/document/11098916}
}

@article{KGF,
  author = {Yang, Jie and Li, Yapeng and Wang, Guoyin and Chen, Zhong and Wu, Di},
  title = {{An End-to-end Knowledge Graph Fused Graph Neural Network for Accurate Protein-Protein Interactions Prediction}},
  journal = {IEEE/ACM Transactions on Computational Biology and Bioinformatics},
  volume = {21},
  number = {6},
  pages = {2518--2530},
  year = {2024},
  doi = {10.1109/TCBB.2024.3486216},
  source = {https://wudi1989.github.io/Homepage/\#Publications},
  sourceposition = {Selected Publications, 2024, item 4},
  sourceurl = {https://ieeexplore.ieee.org/document/10734144}
}

@article{wu2024mmlf,
  author  = {Wu, Di and Zhang, Peng and He, Yi and Luo, Xin},
  title   = {{MMLF}: Multi-metric latent feature analysis for high-dimensional and incomplete data},
  journal = {IEEE Transactions on Services Computing},
  volume  = {17},
  number  = {2},
  pages   = {575--588},
  year    = {2024},
  doi = {10.1109/tsc.2023.3331570}
}

@article{xu2025tsmc,
  author  = {Xu, Ruiyang and Wu, Di and Wang, Renfang and Luo, Xin},
  title   = {A highly-accurate three-way decision-incorporated online sparse streaming features selection model},
  journal = {IEEE Transactions on Systems, Man, and Cybernetics: Systems},
  volume = {55},
  number = {6},
  pages = {4258--4272},
  year = {2025},
  doi = {10.1109/TSMC.2025.3548648}
}

@article{wu2025orautoencoder,
  author  = {Wu, Di and Hu, Yuanpeng and Liu, Kechen and Li, Jing and Wang, Xianmin and Deng, Song and Zheng, Nenggan and Luo, Xin},
  title   = {An outlier-resilient autoencoder for representing high-dimensional and incomplete data},
  journal = {IEEE Transactions on Emerging Topics in Computational Intelligence},
  volume  = {9},
  number  = {2},
  pages   = {1379--1391},
  year    = {2025},
  doi = {10.1109/tetci.2024.3437370}
}

@article{zhuo2025tkdd,
  author = {Zhuo, Shengda and Wu, Di and He, Yi and Huang, Shuqiang and Wu, Xindong},
  title = {{Online Learning from Mix-typed, Drifted, and Incomplete Streaming Features}},
  journal = {ACM Transactions on Knowledge Discovery from Data},
  volume = {19},
  number = {8},
  pages = {150:1--150:28},
  year = {2025},
  doi = {10.1145/3744712},
  source = {https://wudi1989.github.io/Homepage/\#Publications},
  sourceposition = {Selected Publications, 2025, item 2},
  sourceurl = {https://dl.acm.org/doi/full/10.1145/3744712}
}

@article{wu2025tnnls,
  author  = {Wu, Di and Li, Zechao and Yu, Zhikai and He, Yi and Luo, Xin},
  title   = {Robust low-rank latent feature analysis for spatiotemporal signal recovery},
  journal = {IEEE Transactions on Neural Networks and Learning Systems},
  volume  = {36},
  number  = {2},
  pages   = {2829--2842},
  year    = {2025},
  doi = {10.1109/TNNLS.2023.3339786}
}

@article{you2023tkde,
  author = {You, Dianlong and Xiao, Jiawei and Wang, Yang and Yan, Huigui and Wu, Di and Chen, Zhen and Shen, Limin and Wu, Xindong},
  title = {{Online Learning From Incomplete and Imbalanced Data Streams}},
  journal = {IEEE Transactions on Knowledge and Data Engineering},
  volume = {35},
  number = {10},
  pages = {10650--10665},
  year = {2023},
  doi = {10.1109/TKDE.2023.3250472},
  source = {https://wudi1989.github.io/Homepage/\#Publications},
  sourceposition = {Selected Publications, 2023, item 7},
  sourceurl = {https://ieeexplore.ieee.org/document/10058539}
}

@article{BaPPI,
  author  = {Tang, Tao and Li, Tianyang and Li, Weizhuo and Cao, Xiaofeng and Liu, Yuansheng and Zeng, Xiangxiang},
  title   = {Anti-symmetric framework for balanced learning of protein--protein interactions},
  journal = {Bioinformatics},
  volume  = {40},
  number  = {10},
  pages   = {btae603},
  year    = {2024},
  doi = {10.1093/bioinformatics/btae603}
}

@article{wu2026tpami,
  author  = {Wu, Di and Li, Shihui and He, Yi and Luo, Xin and Gao, Xinbo},
  title   = {Non-gradient hash factor learning for high-dimensional and incomplete data representation learning},
  journal = {IEEE Transactions on Pattern Analysis and Machine Intelligence},
  volume  = {48},
  number  = {5},
  pages   = {5811--5826},
  year    = {2026},
  doi = {10.1109/tpami.2026.3653780}
}

@article{deng2023tsc,
  author = {Deng, Song and Zhai, Yujia and Wu, Di and Yue, Dong and Fu, Xiong and He, Yi},
  title = {{A Lightweight Dynamic Storage Algorithm with Adaptive Encoding for Energy Internet}},
  journal = {IEEE Transactions on Services Computing},
  volume = {16},
  number = {5},
  pages = {3115--3128},
  year = {2023},
  doi = {10.1109/TSC.2023.3262635},
  source = {https://wudi1989.github.io/Homepage/\#Publications},
  sourceposition = {Selected Publications, 2023, item 8},
  sourceurl = {https://ieeexplore.ieee.org/document/10089192}
}

@article{wu2026tsmc,
  author  = {Wu, Di and Liang, Cheng and He, Yi and Qiao, Yan and Luo, Xin},
  title   = {Multimetric autoencoder for representing high-dimensional and incomplete data},
  journal = {IEEE Transactions on Systems, Man, and Cybernetics: Systems},
  volume  = {56},
  number  = {3},
  pages   = {1533--1546},
  year    = {2026},
  doi = {10.1109/tsmc.2025.3646863}
}

@inproceedings{liang2023mma,
  author = {Liang, Cheng and Wu, Di and He, Yi and Huang, Teng and Chen, Zhong and Luo, Xin},
  title     = {{MMA}: Multi-metric-autoencoder for analyzing high-dimensional and incomplete data},
  booktitle = {European Conference on Machine Learning and Principles and Practice of Knowledge Discovery in Databases},
  year      = {2023},
  pages = {3--19},
  doi = {10.1007/978-3-031-43424-2_1}
}

@article{wu2026schemarag,
  author  = {Wu, Di and Tang, Zetong and He, Yi and Luo, Xin},
  title   = {{SchemaRAG}: A schema-aware retrieval-augmented generation framework for text-to-{SQL}},
  journal = {Proceedings of the ACM on Management of Data},
  volume  = {4},
  number  = {1},
  pages   = {1--26},
  year    = {2026},
  doi = {10.1145/3786696}
}

@article{you2023infosci,
  author = {You, Dianlong and Dong, Siqi and Niu, Shina and Yan, Huigui and Chen, Zhen and Jin, Shunfu and Wu, Di and Wu, Xindong},
  title = {{Local causal structure learning for streaming features}},
  journal = {Information Sciences},
  volume = {647},
  pages = {119502},
  year = {2023},
  doi = {10.1016/j.ins.2023.119502},
  source = {https://wudi1989.github.io/Homepage/\#Publications},
  sourceposition = {Selected Publications, 2023, item 11},
  sourceurl = {https://www.sciencedirect.com/science/article/abs/pii/S0020025523010873}
}

@article{wu2026tdsc,
  author  = {Wu, Di and Zhong, Shuai and He, Yi and Luo, Xin and Gao, Xinbo},
  title   = {Federated latent factorization of tensors for privacy-preserving representation learning to large-scale dynamic weighted directed network},
  journal = {IEEE Transactions on Dependable and Secure Computing},
  volume  = {23},
  number  = {4},
  pages   = {8431--8446},
  year    = {2026},
  doi = {10.1109/tdsc.2026.3683950}
}

@article{yang2024tfuzz,
  author = {Yang, Jie and Wang, Xiaoqi and Wang, Guoyin and Zhang, Qinghua and Zheng, Nenggan and Wu, Di},
  title = {{Fuzziness-based three-way decision with neighborhood rough sets under the framework of shadowed sets}},
  journal = {IEEE Transactions on Fuzzy Systems},
  volume = {32},
  number = {9},
  pages = {4976--4988},
  year = {2024},
  doi = {10.1109/TFUZZ.2024.3399769},
  source = {https://wudi1989.github.io/Homepage/\#Publications},
  sourceposition = {Selected Publications, 2024, item 3},
  sourceurl = {https://ieeexplore.ieee.org/abstract/document/10529615}
}

@inproceedings{wu2026cmfeln,
  author = {Wu, Di and Sun, Hongyi and Xu, Haichao and Chen, Jia and Chen, Zhong and Yang, Jie},
  title = {{CMF-ELN: A Cross-Modal-Fused End-to-end Learning Network for Cold-Start Drug-Drug Interaction Prediction}},
  booktitle = {Proceedings of the 32nd ACM SIGKDD Conference on Knowledge Discovery and Data Mining V.2},
  pages = {5419--5430},
  year = {2026},
  doi = {10.1145/3770855.3817946},
  source = {https://wudi1989.github.io/Homepage/\#Publications},
  sourceposition = {Selected Publications, 2026, item 3},
  sourceurl = {https://doi.org/10.1145/3770855.3817946}
}

@article{yang2024ins1,
  author = {Yang, Jie and Qin, Xiaodan and Wang, Guoyin and Zhang, Qinghua and Li, Shuai and Wu, Di},
  title = {{Attribute Reduction for Hierarchical Classification Based on Improved Fuzzy Rough Set}},
  journal = {Information Sciences},
  volume = {677},
  pages = {120900},
  year = {2024},
  doi = {10.1016/j.ins.2024.120900},
  source = {https://wudi1989.github.io/Homepage/\#Publications},
  sourceposition = {Selected Publications, 2024, item 6},
  sourceurl = {https://www.sciencedirect.com/science/article/abs/pii/S0020025524008144}
}

@article{wu2023aaai,
  author = {Wu, Di and Zhuo, Shengda and Wang, Yu and Chen, Zhong and He, Yi},
  title = {{Online Semi-Supervised Learning with Mix-Typed Streaming Features}},
  journal = {Proceedings of the AAAI Conference on Artificial Intelligence},
  volume = {37},
  number = {4},
  pages = {4720--4728},
  year = {2023},
  doi = {10.1609/aaai.v37i4.25596},
  source = {https://wudi1989.github.io/Homepage/\#Publications},
  sourceposition = {Selected Publications, 2023, item 4},
  sourceurl = {https://ojs.aaai.org/index.php/AAAI/article/view/25596}
}

@article{yang2024ins2,
  author = {Yang, Jie and Kuang, Juncheng and Wang, Guoyin and Zhang, Qinghua and Liu, Yanmin and Liu, Qun and Xia, Deyou and Li, Shuai and Wang, Xiaoqi and Wu, Di},
  title = {{Adaptive three-way KNN classifier using density-based granular balls}},
  journal = {Information Sciences},
  volume = {678},
  pages = {120858},
  year = {2024},
  doi = {10.1016/j.ins.2024.120858},
  source = {https://wudi1989.github.io/Homepage/\#Publications},
  sourceposition = {Selected Publications, 2024, item 7},
  sourceurl = {https://www.sciencedirect.com/science/article/abs/pii/S0020025524007722}
}

@book{wu2023book,
  author = {Wu, Di},
  title = {{Robust Latent Feature Learning for Incomplete Big Data}},
  publisher = {Springer},
  address = {Singapore},
  year = {2023},
  doi = {10.1007/978-981-19-8140-1},
  source = {https://wudi1989.github.io/Homepage/\#Publications},
  sourceposition = {Selected Publications, 2023, item 6},
  sourceurl = {https://link.springer.com/book/10.1007/978-981-19-8140-1}
}

@article{yang2025tfuzzoutlier,
  author = {Yang, Jie and Lu, Feng and Wang, Guoyin and Xia, Shuyin and Zhang, Qinghua and Liu, Yi and Wang, Yi and Wu, Di},
  title = {{Three-Way Outlier Detection Based on Shadowed Granular-Balls}},
  journal = {IEEE Transactions on Fuzzy Systems},
  year = {2025},
  note = {doi: \href{https://doi.org/10.1109/TFUZZ.2025.3625229}{10.1109/TFUZZ.2025.3625229}},
  doi = {10.1109/TFUZZ.2025.3625229},
  source = {https://wudi1989.github.io/Homepage/\#Publications},
  sourceposition = {Selected Publications, 2025, item 3},
  sourceurl = {https://ieeexplore.ieee.org/abstract/document/11217198/}
}

@article{he2026eswa,
  author = {He, Jialan and Li, Shihui and Xie, Tangtang and Chen, Jia and Wu, Di},
  title = {{Bit-level importance coding for federated hash latent factor learning}},
  journal = {Expert Systems with Applications},
  volume = {329},
  pages = {132990},
  year = {2026},
  doi = {10.1016/j.eswa.2026.132990},
  source = {https://wudi1989.github.io/Homepage/\#Publications},
  sourceposition = {Selected Publications, 2026, item 9},
  sourceurl = {https://doi.org/10.1016/j.eswa.2026.132990}
}

@inproceedings{yu2026www,
  author    = {Yu, Chengjun and Wu, Di and He, Yi and Chen, Jia and Luo, Xin},
  title     = {Federated latent factor learning for privacy-preserving spatio-temporal signal recovery},
  booktitle = {Proceedings of the ACM Web Conference 2026},
  year = {2026},
  pages = {2905--2916},
  doi = {10.1145/3774904.3792353}
}

@inproceedings{wang2026kdd,
  author = {Wang, Yulin and He, Yi and You, Dianlong and Wu, Di},
  title = {{Online Learning for Wild Streaming Data with Delayed Feedback}},
  booktitle = {Proceedings of the 32nd ACM SIGKDD Conference on Knowledge Discovery and Data Mining V.2},
  pages = {5196--5207},
  year = {2026},
  doi = {10.1145/3770855.3817951},
  source = {https://wudi1989.github.io/Homepage/\#Publications},
  sourceposition = {Selected Publications, 2026, item 6},
  sourceurl = {https://doi.org/10.1145/3770855.3817951}
}

@article{yu2026tii,
  author = {Yan, Yu and Lu, Gang and Yan, Xiaoqing and Xia, Peng and Chen, Jia and Yang, Jie and Wu, Di},
  title = {{A Hybrid End-to-End Neural Network for Accurate Global Natural Gas Trade Forecast}},
  journal = {IEEE Transactions on Industrial Informatics},
  volume = {22},
  number = {7},
  pages = {5642--5653},
  year = {2026},
  doi = {10.1109/TII.2026.3669226},
  source = {https://wudi1989.github.io/Homepage/\#Publications},
  sourceposition = {Selected Publications, 2026, item 8},
  sourceurl = {https://ieeexplore.ieee.org/abstract/document/11514091}
}

@article{huang2024tce,
  author = {Huang, Teng and Liang, Cheng and Wu, Di and He, Yi},
  title = {{A Debiasing Autoencoder for Recommender System}},
  journal = {IEEE Transactions on Consumer Electronics},
  volume = {70},
  number = {1},
  pages = {3603--3613},
  year = {2024},
  doi = {10.1109/TCE.2023.3281521},
  source = {https://wudi1989.github.io/Homepage/\#Publications},
  sourceposition = {Selected Publications, 2023, item 9},
  sourceurl = {https://ieeexplore.ieee.org/document/10139819}
}

@article{gillisBias,
  author = {Gillis, Jesse and Ballouz, Sara and Pavlidis, Paul},
  title = {Bias tradeoffs in the creation and analysis of protein-protein interaction networks},
  journal = {Journal of Proteomics},
  volume = {100},
  pages = {44--54},
  year = {2014},
  doi = {10.1016/j.jprot.2014.01.020}
}

@inproceedings{lvInterNovel,
  author = {Lv, Guofeng and Hu, Zhiqiang and Bi, Yanguang and Zhang, Shaoting},
  title = {{Learning Unknown from Correlations: Graph Neural Network for Inter-novel-protein Interaction Prediction}},
  booktitle = {Proceedings of the Thirtieth International Joint Conference on Artificial Intelligence},
  pages = {3677--3683},
  year = {2021},
  doi = {10.24963/ijcai.2021/506}
}

@article{nodeCollab,
  author = {Yuan, Ye and Wang, Ying and Luo, Xin},
  title = {{A Node-Collaboration-Informed Graph Convolutional Network for Highly Accurate Representation to Undirected Weighted Graph}},
  journal = {IEEE Transactions on Neural Networks and Learning Systems},
  volume = {36},
  number = {6},
  pages = {11507--11519},
  year = {2025},
  doi = {10.1109/tnnls.2024.3514652}
}

@article{kHop,
  author = {Chen, Jiufang and Luo, Xin and Yuan, Ye and Wang, Zidong},
  title = {{Enhancing graph convolutional networks with an efficient k-hop neighborhood approach}},
  journal = {Information Fusion},
  volume = {124},
  pages = {103297},
  year = {2025},
  doi = {10.1016/j.inffus.2025.103297}
}

@article{luoVGAE,
  author = {Luo, Xin and Wang, Liwei and Hu, Pengwei and Hu, Lun},
  title = {{Predicting Protein-Protein Interactions Using Sequence and Network Information via Variational Graph Autoencoder}},
  journal = {IEEE/ACM Transactions on Computational Biology and Bioinformatics},
  volume = {20},
  number = {5},
  pages = {3182--3194},
  year = {2023},
  doi = {10.1109/tcbb.2023.3273567}
}

@article{biAuto,
  author = {Bi, Fanghui and He, Tiantian and Luo, Xin},
  title = {{A Fast Nonnegative Autoencoder-Based Approach to Latent Feature Analysis on High-Dimensional and Incomplete Data}},
  journal = {IEEE Transactions on Services Computing},
  year = {2024},
  doi = {10.1109/tsc.2023.3319713},
  volume = {17},
  number = {3},
  pages = {733--746}
}

@article{predictionSampling,
  author = {Wu, Di and Luo, Xin and He, Yi and Zhou, Mengchu},
  title = {{A Prediction-Sampling-Based Multilayer-Structured Latent Factor Model for Accurate Representation to High-Dimensional and Sparse Data}},
  journal = {IEEE Transactions on Neural Networks and Learning Systems},
  volume = {35},
  number = {3},
  pages = {3845--3858},
  year = {2024},
  doi = {10.1109/tnnls.2022.3200009}
}

@article{youDescriptors,
  author = {You, Zhu-Hong and Li, Shuai and Gao, Xin and Luo, Xin and Ji, Zhen},
  title = {{Large-Scale Protein-Protein Interactions Detection by Integrating Big Biosensing Data with Computational Model}},
  journal = {BioMed Research International},
  volume = {2014},
  pages = {1--9},
  year = {2014},
  doi = {10.1155/2014/598129}
}

@article{youLowRankPPI,
  author = {You, Zhu-Hong and Zhou, MengChu and Luo, Xin and Li, Shuai},
  title = {{Highly Efficient Framework for Predicting Interactions Between Proteins}},
  journal = {IEEE Transactions on Cybernetics},
  volume = {47},
  number = {3},
  pages = {731--743},
  year = {2017},
  doi = {10.1109/tcyb.2016.2524994}
}

@article{huangGlobal,
  author = {Huang, Yu-An and You, Zhu-Hong and Chen, Xing and Chan, Keith and Luo, Xin},
  title = {{Sequence-based prediction of protein-protein interactions using weighted sparse representation model combined with global encoding}},
  journal = {BMC Bioinformatics},
  volume = {17},
  number = {1},
  pages = {184},
  year = {2016},
  doi = {10.1186/s12859-016-1035-4}
}

@article{huangSubstitution,
  fullnames = {yes},
  author = {Huang, Yu-An and You, Zhu-Hong and Li, Xiao and Chen, Xing and Hu, Pengwei and Li, Shuai and Luo, Xin},
  title = {{Construction of reliable protein--protein interaction networks using weighted sparse representation based classifier with pseudo substitution matrix representation features}},
  journal = {Neurocomputing},
  volume = {218},
  pages = {131--138},
  year = {2016},
  doi = {10.1016/j.neucom.2016.08.063}
}

@article{huCleavage,
  author = {Hu, Lun and Hu, Pengwei and Luo, Xin and Yuan, Xiaohui and You, Zhu-Hong},
  title = {{Incorporating the Coevolving Information of Substrates in Predicting HIV-1 Protease Cleavage Sites}},
  journal = {IEEE/ACM Transactions on Computational Biology and Bioinformatics},
  year = {2020},
  doi = {10.1109/tcbb.2019.2914208},
  volume = {17},
  number = {6},
  pages = {2017--2028}
}

@inproceedings{huCoevolution,
  author = {Hu, Lun and Zhao, Bo-Wei and Yang, Shicheng and Luo, Xin and Zhou, MengChu},
  title = {{Predicting Large-scale Protein-protein Interactions by Extracting Coevolutionary Patterns with MapReduce Paradigm}},
  booktitle = {2021 IEEE International Conference on Systems, Man, and Cybernetics (SMC)},
  pages = {939--944},
  year = {2021},
  doi = {10.1109/smc52423.2021.9658839}
}

@article{huDistributed,
  author = {Hu, Lun and Yang, Shicheng and Luo, Xin and Yuan, Huaqiang and Sedraoui, Khaled and Zhou, MengChu},
  title = {{A Distributed Framework for Large-scale Protein-protein Interaction Data Analysis and Prediction Using MapReduce}},
  journal = {IEEE/CAA Journal of Automatica Sinica},
  volume = {9},
  number = {1},
  pages = {160--172},
  year = {2022},
  doi = {10.1109/jas.2021.1004198}
}

@article{luoCF,
  author = {Luo, Xin and You, Zhuhong and Zhou, Mengchu and Li, Shuai and Leung, Hareton and Xia, Yunni and Zhu, Qingsheng},
  title = {{A Highly Efficient Approach to Protein Interactome Mapping Based on Collaborative Filtering Framework}},
  journal = {Scientific Reports},
  volume = {5},
  number = {1},
  pages = {7702},
  year = {2015},
  doi = {10.1038/srep07702}
}

@article{luoTopology,
  author = {Luo, Xin and Ming, Zhong and You, Zhuhong and Li, Shuai and Xia, Yunni and Leung, Hareton},
  title = {{Improving network topology-based protein interactome mapping via collaborative filtering}},
  journal = {Knowledge-Based Systems},
  volume = {90},
  pages = {23--32},
  year = {2015},
  doi = {10.1016/j.knosys.2015.10.003}
}

@article{huComplex,
  author = {Hu, Lun and Yuan, Xiaohui and Liu, Xing and Xiong, Shengwu and Luo, Xin},
  title = {{Efficiently Detecting Protein Complexes from Protein Interaction Networks via Alternating Direction Method of Multipliers}},
  journal = {IEEE/ACM Transactions on Computational Biology and Bioinformatics},
  volume = {16},
  number = {6},
  pages = {1922--1935},
  year = {2019},
  doi = {10.1109/tcbb.2018.2844256}
}

@article{huOverlap,
  author = {Hu, Lun and Zhang, Jun and Pan, Xiangyu and Luo, Xin and Yuan, Huaqiang},
  title = {{An Effective Link-Based Clustering Algorithm for Detecting Overlapping Protein Complexes in Protein-Protein Interaction Networks}},
  journal = {IEEE Transactions on Network Science and Engineering},
  volume = {8},
  number = {4},
  pages = {3275--3289},
  year = {2021},
  doi = {10.1109/tnse.2021.3109880}
}

@article{huFuzzy,
  author = {Hu, Lun and Pan, Xiangyu and Tang, Zehai and Luo, Xin},
  title = {{A Fast Fuzzy Clustering Algorithm for Complex Networks via a Generalized Momentum Method}},
  journal = {IEEE Transactions on Fuzzy Systems},
  year = {2022},
  doi = {10.1109/tfuzz.2021.3117442},
  volume = {30},
  number = {9},
  pages = {3473--3485}
}

@article{multiComplex,
  fullnames = {yes},
  author = {Yang, Yue and Hu, Lun and Li, Guodong and Li, Dongxu and Hu, Pengwei and Luo, Xin},
  title = {{FMvPCI: A Multiview Fusion Neural Network for Identifying Protein Complex via Fuzzy Clustering}},
  journal = {IEEE Transactions on Systems, Man, and Cybernetics: Systems},
  volume = {55},
  number = {9},
  pages = {6189--6202},
  year = {2025},
  doi = {10.1109/tsmc.2025.3578348}
}

@inproceedings{symLatent,
  author = {Luo, Xin and Shang, Ming-Sheng},
  title = {{Symmetric Non-negative Latent Factor Models for Undirected Large Networks}},
  booktitle = {Proceedings of the Twenty-Sixth International Joint Conference on Artificial Intelligence},
  pages = {2435--2442},
  year = {2017},
  doi = {10.24963/ijcai.2017/339}
}

@article{secondSym,
  author = {Li, Weiling and Wang, Renfang and Luo, Xin and Zhou, MengChu},
  title = {{A Second-Order Symmetric Non-Negative Latent Factor Model for Undirected Weighted Network Representation}},
  journal = {IEEE Transactions on Network Science and Engineering},
  volume = {10},
  number = {2},
  pages = {606--618},
  year = {2023},
  doi = {10.1109/tnse.2022.3206802}
}

@article{symmetricGNN,
  author = {Chen, Jiufang and Yuan, Ye and Luo, Xin},
  title = {{SDGNN: Symmetry-Preserving Dual-Stream Graph Neural Networks}},
  journal = {IEEE/CAA Journal of Automatica Sinica},
  volume = {11},
  number = {7},
  pages = {1717--1719},
  year = {2024},
  doi = {10.1109/jas.2024.124410}
}

@article{neighborRes,
  author = {Chen, Jiufang and Yuan, Ye and Luo, Xin and Gao, Xinbo},
  title = {{An Adaptive Neighborhood-Resonated Graph Convolution Network for Undirected Weighted Graph Representation}},
  journal = {IEEE Transactions on Neural Networks and Learning Systems},
  volume = {36},
  number = {11},
  pages = {19939--19950},
  year = {2025},
  doi = {10.1109/tnnls.2025.3589224}
}

@article{polarMP,
  author = {He, Tiantian and Liu, Yang and Ong, Yew-Soon and Wu, Xiaohu and Luo, Xin},
  title = {{Polarized message-passing in graph neural networks}},
  journal = {Artificial Intelligence},
  volume = {331},
  pages = {104129},
  year = {2024},
  doi = {10.1016/j.artint.2024.104129}
}

@inproceedings{chengElastic,
  author = {Cheng, Xi and Luo, Xin},
  title = {{Elastic net-regularized latent factor model for recommender systems}},
  booktitle = {2018 IEEE 15th International Conference on Networking, Sensing and Control (ICNSC)},
  year = {2018},
  doi = {10.1109/icnsc.2018.8361354},
  pages = {1--7}
}

@article{yuanBias,
  author = {Yuan, Ye and Luo, Xin and Shang, Ming-Sheng},
  title = {{Effects of preprocessing and training biases in latent factor models for recommender systems}},
  journal = {Neurocomputing},
  year = {2018},
  doi = {10.1016/j.neucom.2017.10.040},
  volume = {275},
  pages = {2019--2030}
}

@article{yuanDivergence,
  author = {Yuan, Ye and Luo, Xin and Zhou, MengChu},
  title = {{Adaptive Divergence-Based Non-Negative Latent Factor Analysis of High-Dimensional and Incomplete Matrices From Industrial Applications}},
  journal = {IEEE Transactions on Emerging Topics in Computational Intelligence},
  year = {2024},
  doi = {10.1109/tetci.2023.3332550},
  volume = {8},
  number = {2},
  pages = {1209--1222}
}

@article{shangRandom,
  author = {Shang, Mingsheng and Luo, Xin and Liu, Zhigang and Chen, Jia and Yuan, Ye and Zhou, MengChu},
  title = {{Randomized latent factor model for high-dimensional and sparse matrices from industrial applications}},
  journal = {IEEE/CAA Journal of Automatica Sinica},
  year = {2019},
  doi = {10.1109/jas.2018.7511189},
  volume = {6},
  number = {1},
  pages = {131--141}
}

@inproceedings{zhongRelaxed,
  author = {Zhong, Yurong and Luo, Xin},
  title = {{Relaxed Symmetric Non-negative Latent Factor Analysis for Large-scale Undirected Weighted Networks}},
  booktitle = {2021 IEEE International Conference on Systems, Man, and Cybernetics (SMC)},
  year = {2021},
  doi = {10.1109/smc52423.2021.9658597},
  pages = {3050--3055}
}

@inproceedings{zhongGeneralized,
  author = {Zhong, Yurong and Luo, Xin},
  title = {{Generalized Symmetric Nonnegative Latent Factor Analysis for Large-scale Undirected Weighted Networks}},
  booktitle = {2021 International Joint Conference on Neural Networks (IJCNN)},
  year = {2021},
  doi = {10.1109/ijcnn52387.2021.9533780},
  pages = {1--8}
}

@inproceedings{zhongMulti,
  author = {Zhong, Yurong and Xie, Zhe and Li, Weiling and Luo, Xin},
  title = {{Multi-Constrained Symmetric Nonnegative Latent Factor Analysis for Accurately Representing Undirected Weighted Networks}},
  booktitle = {2023 IEEE International Conference on Systems, Man, and Cybernetics (SMC)},
  year = {2023},
  doi = {10.1109/smc53992.2023.10393979},
  pages = {4920--4925}
}

@inproceedings{zhongADMM,
  author = {Zhong, Yurong and Luo, Xin},
  title = {{Alternating-direction-method of Multipliers-Based Symmetric Nonnegative Latent Factor Analysis for Large-scale Undirected Weighted Networks}},
  booktitle = {2021 IEEE 17th International Conference on Automation Science and Engineering (CASE)},
  year = {2021},
  doi = {10.1109/case49439.2021.9551403},
  pages = {1527--1532}
}

@inproceedings{liNewton,
  author = {Li, Weiling and Luo, Xin},
  title = {{A Truncated Newton Method-Based Symmetric Non-negative Latent Factor Model for Large-scale Undirected Networks Representation}},
  booktitle = {2021 IEEE International Conference on Systems, Man, and Cybernetics (SMC)},
  year = {2021},
  doi = {10.1109/smc52423.2021.9658687},
  pages = {1699--1704}
}

@inproceedings{biLight,
  author = {Bi, Fanghui and He, Tiantian and Luo, Xin},
  title = {{A Two-Stream Light Graph Convolution Network-based Latent Factor Model for Accurate Cloud Service QoS Estimation}},
  booktitle = {2022 IEEE International Conference on Data Mining (ICDM)},
  year = {2022},
  doi = {10.1109/icdm54844.2022.00097},
  pages = {855--860}
}

@article{liuConvergence,
  author = {Liu, Zhigang and Luo, Xin and Wang, Zidong},
  title = {{Convergence Analysis of Single Latent Factor-Dependent, Nonnegative, and Multiplicative Update-Based Nonnegative Latent Factor Models}},
  journal = {IEEE Transactions on Neural Networks and Learning Systems},
  year = {2021},
  doi = {10.1109/tnnls.2020.2990990},
  volume = {32},
  number = {4},
  pages = {1737--1749}
}

@inproceedings{yuanGeneralized,
  author = {Yuan, Ye and Luo, Xin and Shang, Mingsheng and Wu, Di},
  title = {{A Generalized and Fast-converging Non-negative Latent Factor Model for Predicting User Preferences in Recommender Systems}},
  booktitle = {Proceedings of The Web Conference 2020},
  year = {2020},
  doi = {10.1145/3366423.3380133},
  pages = {498--507}
}

@article{biProximal,
  author = {Bi, Fanghui and Luo, Xin and Shen, Bo and Dong, Hongli and Wang, Zidong},
  title = {{Proximal Alternating-Direction-Method-of-Multipliers-Incorporated Nonnegative Latent Factor Analysis}},
  journal = {IEEE/CAA Journal of Automatica Sinica},
  year = {2023},
  doi = {10.1109/jas.2023.123474},
  volume = {10},
  number = {6},
  pages = {1388--1406}
}

@article{yuanPI,
  author = {Yuan, Ye and Lu, Siyang and Luo, Xin},
  title = {{A Proportional Integral Controller-Enhanced Non-Negative Latent Factor Analysis Model}},
  journal = {IEEE/CAA Journal of Automatica Sinica},
  year = {2025},
  doi = {10.1109/jas.2024.125055},
  volume = {12},
  number = {6},
  pages = {1246--1259}
}

@article{liPID,
  author = {Li, Jinli and Yuan, Ye and Ruan, Tao and Chen, Jia and Luo, Xin},
  title = {{A proportional-integral-derivative-incorporated stochastic gradient descent-based latent factor analysis model}},
  journal = {Neurocomputing},
  year = {2021},
  doi = {10.1016/j.neucom.2020.11.029},
  volume = {427},
  pages = {29--39}
}

@article{chenHyper,
  author = {Chen, Jiufang and Yuan, Ye and Ruan, Tao and Chen, Jia and Luo, Xin},
  title = {{Hyper-parameter-evolutionary latent factor analysis for high-dimensional and sparse data from recommender systems}},
  journal = {Neurocomputing},
  year = {2021},
  doi = {10.1016/j.neucom.2020.10.030},
  volume = {421},
  pages = {316--328}
}

@article{chenHierarchical,
  author = {Chen, Jia and Luo, Xin and Zhou, Mengchu},
  title = {{Hierarchical Particle Swarm Optimization-incorporated Latent Factor Analysis for Large-Scale Incomplete Matrices}},
  journal = {IEEE Transactions on Big Data},
  year = {2022},
  doi = {10.1109/tbdata.2021.3090905},
  volume = {8},
  number = {6},
  pages = {1524--1536}
}

@article{qinParallel,
  author = {Qin, Wen and Luo, Xin and Li, Shuai and Zhou, MengChu},
  title = {{Parallel Adaptive Stochastic Gradient Descent Algorithms for Latent Factor Analysis of High-Dimensional and Incomplete Industrial Data}},
  journal = {IEEE Transactions on Automation Science and Engineering},
  year = {2024},
  doi = {10.1109/tase.2023.3267609},
  volume = {21},
  number = {3},
  pages = {2716--2729}
}

@article{wangDistributed,
  author = {Wang, Jialiang and Li, Weiling and Luo, Xin},
  title = {{A Distributed Adaptive Second-Order Latent Factor Analysis Model}},
  journal = {IEEE/CAA Journal of Automatica Sinica},
  year = {2024},
  doi = {10.1109/jas.2024.124371},
  volume = {11},
  number = {11},
  pages = {2343--2345}
}

@article{hinRNA,
  fullnames = {yes},
  author = {Zhao, Bo-Wei and Su, Xiao-Rui and Yang, Yue and Li, Dong-Xu and Li, Guo-Dong and Hu, Peng-Wei and Luo, Xin and Hu, Lun},
  title = {{A heterogeneous information network learning model with neighborhood-level structural representation for predicting lncRNA-miRNA interactions}},
  journal = {Computational and Structural Biotechnology Journal},
  volume = {23},
  pages = {2924--2933},
  year = {2024},
  doi = {10.1016/j.csbj.2024.06.032}
}

@article{metaRNA,
  fullnames = {yes},
  author = {Wu, Ming-Yang and Hu, Peng-Wei and You, Zhu-Hong and Zhang, Jun and Hu, Lun and Luo, Xin},
  title = {{Graph-Based Prediction of miRNA-Drug Associations With Multisource Information and Metapath Enhancement Matrices}},
  journal = {IEEE Journal of Biomedical and Health Informatics},
  volume = {30},
  number = {6},
  pages = {4513--4524},
  year = {2026},
  doi = {10.1109/jbhi.2025.3558303}
}

@article{regDrug,
  fullnames = {yes},
  author = {Zhao, Bo-Wei and Su, Xiao-Rui and Yang, Yue and Li, Dong-Xu and Li, Guo-Dong and Hu, Peng-Wei and You, Zhu-Hong and Luo, Xin and Hu, Lun},
  title = {{Regulation-aware graph learning for drug repositioning over heterogeneous biological network}},
  journal = {Information Sciences},
  volume = {686},
  pages = {121360},
  year = {2025},
  doi = {10.1016/j.ins.2024.121360}
}

@inproceedings{qiaoAdapt,
  author = {Qiao, Yantong and Hu, Lun and Zhang, Jun and Hu, Pengwei and Luo, Xin},
  title = {{Adversarial Domain Adaptation for Accurately Predicting the Associations between Herbal Compounds and Target Proteins}},
  booktitle = {2025 IEEE International Conference on Systems, Man, and Cybernetics (SMC)},
  year = {2025},
  doi = {10.1109/SMC58881.2025.11343084},
  pages = {3072--3077}
}

@article{qiaoTargets,
  author = {Qiao, Yantong and Hu, Lun and Zhang, Jun and Hu, Pengwei and Luo, Xin},
  title = {{Identifying novel therapeutic targets of natural compounds in traditional Chinese medicine herbs with hypergraph representation learning}},
  journal = {Briefings in Bioinformatics},
  volume = {26},
  number = {4},
  pages = {bbaf399},
  year = {2025},
  doi = {10.1093/bib/bbaf399}
}
\end{document}